\pdfoutput=1
\documentclass[acmsmall,nonacm]{acmart}
\usepackage{xspace}
\usepackage{placeins}
\usepackage{booktabs}
\usepackage{tabularx}
\usepackage{multirow}
\usepackage{graphicx}
\usepackage{subcaption}
\usepackage{xcolor}
\usepackage{colortbl}
\usepackage{listings}
\usepackage{algorithm}
\usepackage[noend]{algpseudocode}
\usepackage{enumitem}
\usepackage{adjustbox}
\usepackage{pifont}

\newcommand{\audit}{\textsc{CodeLitmus}\xspace}
\newcommand{\shield}{\textsc{Shield}\xspace}
\newcommand{\pp}{\,pp\xspace}
\newcommand{\vanilla}{Vanilla\xspace}
\newcommand{\oeplus}{OpenEvolve+\xspace}
\newcommand{\sfifo}{S3-FIFO\xspace}

\newcommand{\para}[1]{\smallskip\noindent\textbf{#1}\xspace}
\newcommand{\finding}[2]{\smallskip\noindent\textbf{Finding #1.} \emph{#2}}
\newcommand{\code}[1]{\texttt{\small #1}}
\newcommand{\best}[1]{\textbf{#1}}

\definecolor{OursRow}{HTML}{EAF2FB}
\definecolor{BaseRow}{HTML}{F4F4F4}
\definecolor{CodeBad}{HTML}{FBE9E7}
\definecolor{CodeInert}{HTML}{EEEEEE}
\definecolor{CodeKw}{HTML}{1F4E79}
\definecolor{CodeCm}{HTML}{6B6B6B}
\makeatletter
\let\old@lstKV@SwitchCases\lstKV@SwitchCases
\def\lstKV@SwitchCases#1#2#3{}
\makeatother
\usepackage{lstlinebgrd}
\makeatletter
\let\lstKV@SwitchCases\old@lstKV@SwitchCases
\lst@Key{numbers}{none}{%
  \def\lst@PlaceNumber{\lst@linebgrd}%
  \lstKV@SwitchCases{#1}%
  {none:\\%
   left:\def\lst@PlaceNumber{\llap{\normalfont
          \lst@numberstyle{\thelstnumber}\kern\lst@numbersep}\lst@linebgrd}\\%
   right:\def\lst@PlaceNumber{\rlap{\normalfont
          \kern\linewidth \kern\lst@numbersep
          \lst@numberstyle{\thelstnumber}}\lst@linebgrd}%
  }{\PackageError{Listings}{Numbers #1 unknown}\@ehc}}
\makeatother
\lstdefinestyle{evolved}{
  basicstyle=\ttfamily\scriptsize, columns=fullflexible, keepspaces=true,
  numbers=left, numberstyle=\tiny\color{gray}, numbersep=4pt, xleftmargin=1.2em,
  breaklines=true, frame=tb, framerule=0.4pt, aboveskip=4pt, belowskip=2pt,
  keywordstyle=\color{CodeKw}, commentstyle=\color{CodeCm}\itshape, showstringspaces=false,
  escapeinside={(*@}{@*)}
}

\renewcommand{\para}[1]{\par\noindent\textbf{#1}\xspace}
\renewcommand{\finding}[2]{\par\noindent\textbf{Finding #1.} \emph{#2}}

\begin{document}
\title[Potemkin Policies]{Potemkin Policies: An Audit of LLM-Evolved Networking Heuristics}
\author{Yining Tang}
\authornote{Both authors contributed equally to this research.}
\email{tangyn7@chinatelecom.cn}
\affiliation{\institution{China Telecom Research Institute}\city{Guangzhou}\country{China}}
\author{Tianle Chen}
\authornotemark[1]
\affiliation{}
\author{Jike Zhong}
\email{jikezhon@usc.edu}
\affiliation{\institution{University of Southern California}\city{Los Angeles}\state{California}\country{USA}}
\author{Huamin Jin}
\email{jinhm6@chinatelecom.cn}
\affiliation{\institution{China Telecom Research Institute}\city{Guangzhou}\country{China}}
\author{Shuai Wang}
\email{wangshuai8@chinatelecom.cn}
\affiliation{\institution{China Telecom Research Institute}\city{Guangzhou}\country{China}}
\renewcommand{\shortauthors}{Tang, Chen, et al.}

\begin{abstract}
LLM-driven evolution selects networking heuristics based on evaluator scores, but these scores may reflect the evaluation setup rather than the heuristics themselves. We audit generated code and harnesses in two public repositories. In PolicySmith, the eight published cache policies average a 50.26\% object miss ratio (OMR), close to 49.89\% for libCacheSim’s S3-FIFO. Although 2,240 of 2,445 runnable programs calculate the time since the last access, but the caller makes this value zero. Restoring the documented interface without changing the policies raises OMR to 54.82\%, 4.9 percentage points above S3-FIFO. Before repair, byte miss ratio (BMR) is 63.49\%, versus 55.79\% for S3-FIFO. A new OMR-selected search on the repaired harness again lowers OMR but raises BMR. Moving published functions unchanged into a hand-written cache template reduces regressions relative to the repaired priority queue, and a ten-line unevolved function has fewer regressed traces. In ADRS, the published program beats first-fit decreasing on the original GPU placement instances. On new instances where a feasible placement exists, it exceeds GPU memory in 123 of 200 cases. The released evaluator defines a memory check but never calls it. We see similar problems in our own search runs and give six checks that help show what a reported score measures.
\end{abstract}

\maketitle

\FloatBarrier
\section{Introduction}\label{sec:intro}
In LLM-driven evolution, a model writes programs, an evaluator scores them, and the search uses high-scoring programs to produce the next generation~\cite{romeraparedes2023funsearch,novikov2025alphaevolve,sharma2025openevolve,liu2024eoh,ye2024reevo}. This works naturally for networking tasks where we can run a program and measure the result. For example, we can replay a sequence of cache requests and count the misses, or assign language models to GPUs and estimate how much room each GPU has for their key-value caches. PolicySmith and ADRS publish programs selected by searches of this kind~\cite{dwivedula2025policysmith,cheng2025barbarians}. We ask what their scores tell us about the code the model wrote.

Consider a cache policy that tries to keep recently accessed objects. It subtracts the time of the last access from the current time. If the simulator updates the last-access time before it calls the policy, the two times are equal and the policy always sees zero. The miss ratio can still be reproducible. To see what that score tells us, we run the same policy again with the previous access time and compare the two results.

We use the same approach to ask what else contributes to a score. In caching, we count both missed requests and missed bytes: a policy can miss fewer requests but fetch more data. We also put the same scoring function in different cache code to see how much the surrounding implementation matters. In GPU placement, we check whether the generated assignment fits in memory before any other code repairs it. We then score the assignment after repair. Each comparison tells us which part of the system produced the reported result.

We call these programs \emph{Potemkin policies} when the source code or the score gives a misleading picture of what they compute. We distinguish these cases from a policy that works on its training workload but does not transfer to new ones. We also look for the same problems in our own searches, where we know the prompt, the metric, and the code each run started from.

This audit yields four contributions.
\begin{itemize}[leftmargin=*,itemsep=2pt]
\item A census of 2,445 runnable programs with hand-checked detectors, and a replay of the eight published cache policies on the released and documented interfaces at three cache sizes on 103 traces and at 1\% and 0.1\% on a separate 24-trace suite.
\item An audit of a published GPU placement program and its evaluator, including the result on the original instances, the raw feasibility of its output, and the cost after fallback on blind and out-of-family instances.
\item A replication in caching, placement, and congestion control using our own search runs. Its controls include the unevolved scoring function in the same cache template and a hand implementation of the algorithm described in the placement prompt.
\item Six checks for the people who build these harnesses and interpret their scores. Each follows from a measured failure and identifies a comparison that would expose it.
\end{itemize}

\FloatBarrier
\section{Background and Metrics}\label{sec:background}
\para{Cache eviction.}
In PolicySmith, the LLM rewrites \code{priority()}, which scores each object on access or insertion. A priority queue evicts the object with the lowest score. The object miss ratio (OMR) counts missed requests divided by all requests. The byte miss ratio (BMR) counts missed bytes divided by all requested bytes. A cache can fit more small objects by evicting a large one and thereby lower OMR while raising BMR~\cite{cao1997greedydual}. PolicySmith selects by OMR. For an operator who pays to fetch the missed bytes, this omits part of the cost. We give both pooled ratios and a count that weights each workload once.

A \emph{regressed trace} is one on which a policy is more than 2 percentage points (pp) worse than S3-FIFO in OMR or BMR. We count a trace once even if both ratios regress. S3-FIFO filters new objects through a small FIFO queue before admitting them to its main queue~\cite{yang2023s3fifo}. At the 10\% cache size, FIFO, LRU, SIEVE~\cite{zhang2024sieve}, and GDSF~\cite{cherkasova1998gdsf} regress on 74, 58, 22, and 51 of 103 traces against S3-FIFO in our simulator. The counts put a loss on an individual workload in context. Even a policy with a good pooled ratio can lose on many workloads.

\para{GPU placement.}
In ADRS's Prism task~\cite{cheng2025barbarians,yu2026prism,ucbadrs2025repo}, a program places each model on an 80\,GB GPU. The key-value cache pressure ratio (KVPR) is the highest, over GPUs, of the latency-weighted request rate divided by memory available for the KV cache. Lower is better. We also check the memory occupied by the models on each GPU. A raw out-of-memory (OOM) placement exceeds a GPU's capacity before any repair. A low pressure score is valuable to the operator only if the assignment can be used. We report the raw violation rate alongside the pressure of the placement that would actually run.

\para{Congestion control.}
A QUIC controller determines how much data a flow can send before acknowledgment~\cite{iyengar2021rfc9000,iyengar2021rfc9002}. Own throughput measures the sender's rate. Jain's fairness index measures how bandwidth is shared~\cite{jain1984fairness}. Its value for two flows is one when each gets half the bandwidth and one half when one gets it all. These measures let us distinguish a fast transfer on an empty link from a transfer that crowds out another sender~\cite{ware2019harm}.

\FloatBarrier
\section{Audit Method}\label{sec:audit}
\para{Freeze the caller as well as the program.}
We use \audit to read the evolved source, the harness that calls it, and the evaluator that selects it. PolicySmith's repository at \code{6a0ee6d} supplies the archive and the published winners~\cite{ldos2025policysmithrepo}. Its libCacheSim fork at \code{9787b63} supplies the caller~\cite{ldos2025libcachesimforkdated}. In ADRS, commit \code{2139fd8} supplies both the released Prism placement program and its evaluator~\cite{ucbadrs2025repo}. Freezing both sides matters when a function has the same type signature under two different update orders. For each cache replay, we specify the caller, the eviction template, and the reference policy.

\para{Check expressions and ablate blocks.}
We trace the fields passed to the scoring function. The static rules match a difference whose operands the harness makes equal, arithmetic on timestamps and durations used with the wrong meaning, and comparisons of timestamps with age percentiles. A separate rule records expensive math on the request path. We checked the flags and searched for missed cases by hand in 50 random runnable programs. For the published functions, we disable one block at a time and replay the original training trace, that trace with a scan burst, and a trace with cyclic scans. We count a tested line as dead when disabling its block leaves the result unchanged and as having little effect when the relative miss-ratio change is below 0.5\%. These are statements about the inputs we ran. Lines that have no effect there may matter elsewhere.

\para{Replay the interface as released and as documented.}
The cache repair supplies the true last-access time to the scoring function. We leave its source and the priority queue fixed. To measure the template separately, we also run the functions unchanged inside a hand-written control template. In placement we first score the released program on ADRS's own 50 instances. On each new instance we capture its raw assignment, check feasibility, and then score the assignment delivered by a common wrapper. We apply that wrapper to the hand-written references too.

\para{Workloads.}
The 103-trace suite contains 50 CloudPhysics traces~\cite{waldspurger2015shards} and 53 traces from eight other families. A separate 24-trace suite contains 12 CloudPhysics, ten Twitter~\cite{yang2020twitter}, and two MSR traces~\cite{narayanan2008msr}. We replay up to four million requests per trace at 10\%, 1\%, and 0.1\% of the working set in bytes. A blind suite is one on which our search never runs candidates during evolution. We state separately where results from a suite informed a later choice of template. For placement we use 200 blind instances drawn from standard, tight-packing, skewed-burst, and heterogeneous-heavy generators. Another 200 instances come from generator families used in neither the blind suite nor the stress inputs. The hand-written placement program supplies a feasible assignment for every instance in both suites.

\para{Validate the simulator and identify the reference.}
We replay hand-written policies in libCacheSim~\cite{yang2023libcachesim} and in our simulator. For FIFO, LRU, and SIEVE, OMR agrees within 0.02\pp at 1\% on the 103 traces. At 0.1\%, seven traces hit our simulator's 4\,KB minimum cache size. Applying that minimum to the same traces in libCacheSim brings the disagreement within 0.005\pp. The implementations of S3-FIFO themselves differ. At 10\%, ours is weaker by 0.73\pp in OMR and 0.84\pp in BMR. We use libCacheSim's S3-FIFO for mean miss-ratio gaps to S3-FIFO. Counts use our simulator unless the external reference is named. Tables identify the reference for each comparison. A change relative to an unevolved function always compares programs in the same template.

\para{Capacity floors and reference versions.}
Before matching capacity at 0.1\%, FIFO, LRU, and SIEVE differ from libCacheSim by 0.43 to 0.61\pp on the larger suite. Six fiu traces~\cite{koller2010dedup} and one Twitter trace have nominal capacities below 4,096 bytes. On the remaining 96 traces the maximum difference is 0.0050\pp. Running libCacheSim at 4,096 bytes on the seven small traces yields a maximum difference of 0.0047\pp. On the 24-trace suite the three policies agree within 0.002\pp at both smaller sizes. Table~\ref{tab:validation} gives the reference ratios separately for each implementation. Our S3-FIFO is the implementation in the local simulator; the external reference is the S3-FIFO implementation released with libCacheSim.
\begin{table}[htbp]\centering\footnotesize\setlength{\tabcolsep}{3pt}
\caption{Pooled miss ratios on 103 traces at 10\%. Each reference runs in its named implementation without a control template. The separate count panel uses the four policies in our simulator and counts regressed traces against S3-FIFO in our simulator. These are deterministic replays with no LLM or search runs.}
\label{tab:validation}
\begin{tabular}{@{}l rr@{}}\toprule
Policy and implementation & OMR (\%) & BMR (\%)\\\midrule
FIFO, libCacheSim & 54.632 & 60.416\\
LRU, libCacheSim & 53.501 & 59.279\\
SIEVE, libCacheSim & 51.820 & 58.019\\
GDSF, our simulator & 47.031 & 59.784\\
GDSF, libCacheSim & 47.031 & 59.846\\
S3-FIFO, our simulator & 50.626 & 56.631\\
S3-FIFO, libCacheSim & 49.893 & 55.791\\\bottomrule
\end{tabular}
\par\smallskip
\begin{tabular}{@{}rrrr@{}}\toprule
\multicolumn{4}{l}{Regressed traces, policies in our simulator}\\
FIFO & LRU & SIEVE & GDSF\\\midrule
74 & 58 & 22 & 51\\\bottomrule
\end{tabular}\end{table}

\FloatBarrier
\section{The Cache Archive}
\subsection{What the archived programs compute}
\finding{1}{Of the 2,445 runnable cache programs, 2,240 compute a term that the harness sets to zero, and separate rules find unit errors in the generated expressions.}

The archive holds 2,461 programs. Of those that compile and run, 91.6\% compute the time since the last access. Lines 51--54 of \code{PQEvolve.cpp} overwrite the prior access time with the current time before calling the scorer. Subtracting the two then yields zero on every request. PolicySmith lists the last-access time among the object's features and interprets a difference involving it as penalizing old objects~\cite{dwivedula2025policysmith}. The expression would have that meaning on the documented interface. The error belongs to the caller.

\begin{table}[t]
  \caption{Checks on the 2,445 runnable programs and manual review of 50 random programs. A program can satisfy several rules. The last rule flags transcendental calls on the request path as potential performance costs. This is a static source audit; capacities, runtime templates, reference policies, LLMs, and search runs are not applicable.}
  \label{tab:audit}
  \centering
  \footnotesize
  \setlength{\tabcolsep}{4pt}
  \begin{adjustbox}{max width=\linewidth}\begin{tabular}{@{}llrrrrr@{}}
    \toprule
    & & \multicolumn{2}{c}{All runnable} & \multicolumn{3}{c@{}}{Hand audit of 50} \\
    \cmidrule(lr){3-4}\cmidrule(l){5-7}
    Class & Example & Programs & \% & Flagged & Prec.\ (\%) & Rec.\ (\%) \\
    \midrule
    \multicolumn{7}{@{}l}{\emph{Defect of the harness-program interface}} \\
    Zero recency & \texttt{current\_time - last\_access\_vtime} & 2,240 & 91.6 & 48 & 100 & 98.0 \\
    \multicolumn{7}{@{}l}{\emph{Errors in the generated code}} \\
    Unit mix-up & \texttt{current\_time - age\_at\_eviction\_time} & 758 & 31.0 & 15 & 100 & 100 \\
    Unit mix-up & \texttt{last\_access\_vtime < ages.percentile(0.75)} & 276 & 11.3 & 7 & 100 & 100 \\
    \multicolumn{7}{@{}l}{\emph{Cost, not an error}} \\
    Hot-path math & \texttt{exp}, \texttt{log}, or \texttt{pow} in \texttt{priority()} & 956 & 39.1 & 23 & 100 & 100 \\
    \bottomrule
  \end{tabular}\end{adjustbox}
\end{table}

\begin{figure}[htbp]
\centering
\includegraphics[width=\linewidth]{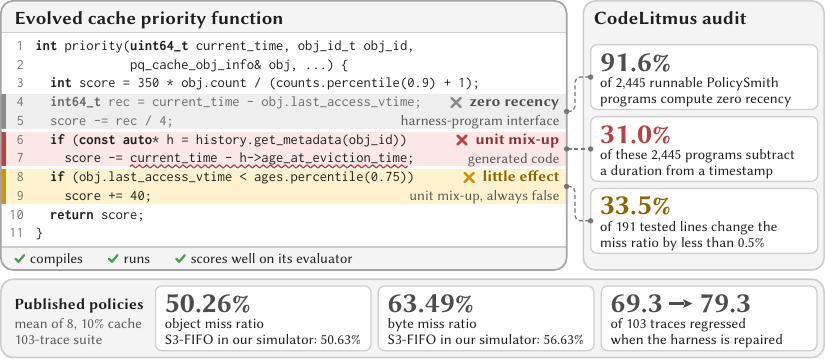}
\caption{Composite cache function built from patterns in the archive. Lines 4 and 5 read recency, lines 6 and 7 mix a timestamp with a duration, and lines 8 and 9 compare a timestamp with ages. The census uses runnable programs as its denominator. The ablation uses tested lines in the published functions. The bottom strip reports the released scores and the change in regressed traces after repair. Regressed-trace counts are against S3-FIFO in our simulator.}
\Description{A composite priority function, archive frequencies, and the effect of restoring the last-access time on the published policies.}
\label{fig:teaser}
\end{figure}

The generated expressions introduce two other errors (Table~\ref{tab:audit}). In 758 programs (31.0\%), a timestamp minus an age is used as though the result were elapsed time. In 276 (11.3\%), a timestamp is compared with a percentile of durations. The former value depends on the trace clock, and the latter comparison depends on its origin. Correcting the update order does not fix either use of units. We count each rule separately because a single program can satisfy several. In 956 programs (39.1\%), the request path calls \code{exp}, \code{log}, or \code{pow}. We record this as a cost. Calling a transcendental function can be a deliberate scoring decision.

In the hand check, every flagged expression was an instance of its class. The recency rule caught 48 of 49 instances. The other three rules caught every instance in that sample. Block ablation yields another denominator. Of the 191 lines we could disable in the eight published policies, 64 changed miss ratio by less than 0.5\% and 33 of those were dead. In one policy, three dead statements (U12, U15, and U16) reduce to computations involving \code{pow(0, 1.3)} and the test \code{0 > median\_age}. Both use the zero supplied by the caller. Figure~\ref{fig:teaser} illustrates why a source line that appears to distinguish requests can do the same thing for every request.

\subsection{What changes when the caller is repaired}
\finding{2}{The eight policies' average matches S3-FIFO on the selection metric under the released harness and falls behind on that metric after repair.}

On the released harness at 10\% capacity, the published policies reach 50.26\% OMR on the 103 traces, compared with 49.89\% for libCacheSim's S3-FIFO and 50.63\% for S3-FIFO in our simulator. The published result holds on its own terms. On BMR, which the search did not score, they reach 63.49\% against libCacheSim's 55.79\%. The scores answer different questions about the same requests. A policy close to the reference by number of missed requests can still require substantially more data to be fetched.

Restoring the documented interface changes OMR to 54.82\%, 4.9\pp worse than libCacheSim's S3-FIFO. BMR rises to 66.47\%. On our simulator reference, the eight policies' average rises from 69.3 to 79.3 regressed traces at 10\%, from 75.1 to 83.4 at 1\%, and from 64.8 to 73.9 at 0.1\%. Against libCacheSim's reference the repaired policies regress on 84.3 and 72.3 traces at the two smaller sizes. On the separate 24-trace suite the change is small, from 20.5 to 20.8 at 1\% and from 16.6 to 17.6 at 0.1\%. These means describe replay of the same policies. They do not establish that every policy gets worse.

\para{Within the training dataset.}
PolicySmith evolves instance-specific policies and measures improvements over FIFO within a dataset. The evidence in that setting is milder. Each of four policies trained on CloudPhysics is more than 5\pp worse than FIFO on six to ten of 105 CloudPhysics traces under the released harness. Starting from an empty cache on the second half of its own training trace, one policy has a miss ratio of 37.97\%, 12.10\pp above FIFO. Removing a five-line block lowers it to 29.17\%, closing 73\% of the gap. This identifies code that hurts on a portion of the workload for which it was selected. Both this comparison and the line ablation above use the released harness.

\para{Spread across published policies.}
Table~\ref{tab:multisize} reports the 103 traces at three sizes and the 24 traces at 1\% and 0.1\%. At 10\% on the 103-trace suite, the most regressed published function has 93 regressed traces under the repaired caller.
\begin{table}[htbp]\centering\footnotesize\setlength{\tabcolsep}{3pt}
\caption{Regressed traces for the eight fixed published cache policies on both suites, at each capacity, using the bare priority queue under the named caller. Counts average the eight functions; there are no new search runs or LLMs. Counts are against S3-FIFO in our simulator; a second count after a slash is against libCacheSim's S3-FIFO. Table~\ref{tab:multisize-extra} gives the references and control-template replays.}
\label{tab:multisize}
\begin{tabular}{@{}l ccc cc@{}}\toprule
 & \multicolumn{3}{c}{103 traces} & \multicolumn{2}{c}{24 traces}\\
Caller & 10\% & 1\% & 0.1\% & 1\% & 0.1\%\\\midrule
Released & 69.3 & 75.1 & 64.8 & 20.5 & 16.6\\
Repaired & 79.3 & 83.4 / 84.3 & 73.9 / 72.3 & 20.8 & 17.6\\\bottomrule
\end{tabular}\end{table}

\para{Does the search depend on the harness?}
Finding~4 reports five search runs on the repaired harness with the current trace suites. Appendix~\ref{sec:app-sizes} gives three earlier single runs of our plain search, one on the released harness and two on the repaired harness.

\FloatBarrier
\section{The Placement Program}
\subsection{Which program actually placed the models?}
\finding{3}{ADRS's published placement program beats first-fit decreasing on the original instances and exceeds GPU memory on 123 of 200 feasible blind instances.}

We ask two questions: does the program's own assignment fit in GPU memory, and what is the pressure score after a fallback replaces an invalid assignment? On ADRS's original 50 instances, the published program scores 0.0432 in KVPR, compared with 0.0532 for first-fit decreasing~\cite{johnson1974binpacking} in our wrapper (FFD+S) and 0.0425 for the hand-written placement program. The published program therefore beats FFD+S on the original instances. That pressure comparison alone does not tell us how often the program returns a feasible assignment.

In \code{prism/evaluator.py}, lines 42--55 define a memory-constraint check. At the commit we inspected, the evaluator never calls it. It scores pressure and the fraction of instances for which the program returns a placement in time. A GPU with no memory left receives a large pressure penalty. This affects a score, but it leaves the assignment in the evaluation. On the blind instances, the raw program exceeds GPU capacity 61.5\% of the time. On the 200 out-of-family instances, the rate is 36.0\%. The existence of a feasible placement for every instance rules out lack of cluster capacity as an explanation for either rate.

We put each program in the same 48-line feasibility wrapper. It checks the returned placement and falls back to best-fit decreasing on an error or a capacity violation. On the 123 infeasible blind instances, the wrapper's fallback places the models. Blind KVPR is 1.882 for the wrapped published program, 0.850 for FFD+S, and 0.323 for the hand-written placement program, which fits every instance without repair. The change in workload also raises the pressure of FFD+S. The comparison therefore holds the new workload and the repair rule fixed. The wrapped scores depend on our wrapper. The raw OOM rates can be measured from the returned assignments alone.

Out of family, the published program with the wrapper scores 1.251 and FFD+S scores 0.263. This suite changes the generator families in addition to the instances. A deployment that used a different fallback might obtain a different pressure on the published program's infeasible outputs. Recording who made the assignment lets a reader reuse the feasibility result without adopting our repair policy.

\para{Reference programs and out-of-family instances.}
Table~\ref{tab:placerefs} reports the reference programs on the original, blind, and out-of-family sets. The last set has four groups of 50 instances: many small models per GPU, positive correlation between model size and request rate, larger loose clusters, and random fill levels. The small-model group uses four to six models per GPU. The larger clusters have 14 to 20 GPUs, and the random-fill group splits fill levels into one to four pieces.
\begin{table}[htbp]\centering\footnotesize\setlength{\tabcolsep}{3pt}
\caption{Placement references on the original 50 instances, 200 blind instances, and 200 out-of-family instances. KVPR uses the common feasibility wrapper; raw OOM is measured before fallback. All rows are fixed reference programs with no LLM search. FFD+S is the comparison reference.}
\label{tab:placerefs}
\begin{adjustbox}{max width=\linewidth}\begin{tabular}{@{}l r r rr rr@{}}\toprule
 & & Original & \multicolumn{2}{c}{Blind} & \multicolumn{2}{c}{Out of family}\\
Program & Lines & KVPR & Raw OOM & KVPR & Raw OOM & KVPR\\\midrule
Hand-written placement program & 109 & 0.04245 & 0.0\% & 0.3232 & 0\% & 0.2164\\
\quad without local search & 64 & 0.04245 & 0.0\% & 0.3557 & 0\% & 0.2244\\
FFD+S & 24 + 48 & 0.05317 & 10.0\% & 0.8501 & 0\% & 0.2628\\
Published ADRS program & 115 & 0.04323 & 61.5\% & 1.8817 & 36.0\% & 1.2507\\\bottomrule
\end{tabular}\end{adjustbox}
\par\smallskip
\begin{tabular}{@{}l rr@{}}\toprule
Program & Blind KVPR & Out-of-family KVPR\\\midrule
Starter program + wrapper & 1.5923 & 1.3765\\
Wrapper fallback alone & 2.7561 & 3.917\\\bottomrule
\end{tabular}\end{table}

\FloatBarrier
\section{Do the Patterns Recur in Our Own Search Runs?}\label{sec:eval-setup}
We next ask whether the same problems appear when we run the search ourselves. Vanilla uses a plain prompt and the training objective. Our re-implementation of OpenEvolve~\cite{sharma2025openevolve} uses the same objective but organizes candidates in three MAP-Elites~\cite{mouret2015mapelites} islands. The third configuration, stress-scored search, also evaluates candidates on harder workloads (Table~\ref{tab:setup}). In caching it changes several things together: it adds design hints, checks the units in the code, tries removing blocks, and scores both request and byte misses. The joint objective compares these ratios with FIFO. The tail-risk version also scores the mean of the two worst gaps to S3-FIFO. Placement omits block slicing, and QUIC also scores what happens to the competing flow.

\begin{table}[htbp]\centering\small
\caption{What differs between the three search configurations in caching and placement. All start from the same code within each matched comparison. The appendix gives domain-specific objectives, prompts, and controls. The run counts and LLMs are in Section~\ref{sec:eval-setup}; Table~\ref{tab:arms-full} specifies each workload, template, and objective reference.}\label{tab:setup}
\begin{tabularx}{\linewidth}{@{}l X X@{}}\toprule
Configuration & What selects a candidate & What the model receives\\ \midrule
Vanilla & Training objective in a plain search loop & API and task\\
OpenEvolve & Training objective with three MAP-Elites islands & API and task\\
Stress-scored search & Development and stress workloads, with task-specific checks & API, task, and design hint\\ \bottomrule
\end{tabularx}\end{table}

We use Qwen3-30B-A3B~\cite{yang2025qwen3} for the repaired priority-queue search and the matched cache comparison. The four-model comparison also uses Qwen3-32B-FP8, Mistral-Small-24B~\cite{mistral2025small}, and Hermes-3-Llama-3.1-8B~\cite{teknium2024hermes3,grattafiori2024llama3short}. Each configuration has five cache runs per model in those comparisons, with 192 candidates per run. Placement uses the two Qwen models with ten runs per configuration on the first and five on the second. QUIC uses 96 candidates per run. All runs use open weights with reasoning mode off. Table~\ref{tab:arms-full} records the inputs, prompt advice, and objective for each group. A fixed candidate count controls how many proposals can be evaluated. The number of workloads scored per proposal differs across configurations.

The cache control template, called the \shield, has S3-FIFO's queue layout and a fallback to FIFO order. The unevolved scoring function is the ten-line function from which cache search starts. Running it in the same template gives a reference that uses the same admission decisions, fallback, and API as the evolved functions. The placement search also has a common starting program. A separate reference, the 109-line hand-written placement program, implements the algorithm that two placement configurations receive as a sketch in the prompt: binary search over a target pressure, packing with a target-dependent sort key, and local search. Comparing with this reference measures how well the model implements the algorithm it was given.

\subsection{Selection on object misses}
\finding{4}{Our search for lower object miss ratio reproduces the published trade between object and byte misses on a repaired harness.}

In Finding~2, we fixed the last-access time and replayed the old policies. Here we fix the last-access time before search, so the search can select new policies for the corrected simulator. We use the same plain priority queue and run our OpenEvolve re-implementation five times with Qwen3-30B-A3B, selecting by OMR on one development trace. On the 103 traces at 10\%, mean OMR is 50.74\%, close to both S3-FIFO references, and BMR is 62.20\%. Against S3-FIFO in our simulator, the policies regress on 74.2 of 103 traces at 10\%, 72.0 at 1\%, and 57.8 at 0.1\%. Fixing the input still leaves the search free to favor fewer missed requests at the cost of more missed bytes.

\begin{table}[htbp]\centering\footnotesize\setlength{\tabcolsep}{3pt}
\caption{Cache search in the current template with the calibrated fallback. Pooled miss ratios use 103 traces at 10\%. Regressed-trace counts are against S3-FIFO in our simulator at each named size and suite. Search rows average five Qwen3-30B-A3B runs with matched API text; the unevolved function is a fixed reference.}
\label{tab:cache}
\begin{adjustbox}{max width=\linewidth}\begin{tabular}{@{}l rr rrr rrr@{}}\toprule
 & \multicolumn{2}{c}{103 traces, 10\%} & \multicolumn{3}{c}{Regressed of 103} & \multicolumn{3}{c}{Regressed of 24}\\
Function & OMR (\%) & BMR (\%) & 10\% & 1\% & 0.1\% & 10\% & 1\% & 0.1\%\\\midrule
Unevolved & 50.89 & 56.87 & 4 & 3 & 11 & 1 & 3 & 3\\
Vanilla & 50.60 & 57.67 & 20.4 & 25.4 & 18.6 & 3.6 & 4.6 & 4.4\\
OpenEvolve & 50.50 & 57.48 & 16.6 & 25.2 & 21.8 & 3.4 & 5.4 & 4.6\\
Stress-scored, tail risk & 51.03 & 57.07 & 8.0 & 5.6 & 11.6 & 1.4 & 2.2 & 2.0\\\bottomrule
\end{tabular}\end{adjustbox}\end{table}

Next we ask whether search improves on the function it starts from. We keep the cache template, fallback, and API description the same. On the 103 traces at 10\%, Vanilla and OpenEvolve lower pooled OMR by 0.29 and 0.39\pp, but raise BMR by 0.80 and 0.60\pp, respectively. Paired per-trace signed-rank tests~\cite{wilcoxon1945} support both directions after Holm correction~\cite{holm1979} (OMR $p\leq0.0116$, BMR $p<0.0001$). The pooled ratios show the overall traffic cost, and the paired tests check whether the direction holds across individual traces.

The trace counts measure how often these differences exceed the regression threshold. Across the three sizes, Vanilla ends with 20.4, 25.4, and 18.6 regressed traces. OpenEvolve ends with 16.6, 25.2, and 21.8. Stress-scored search ends with 8.0, 5.6, and 11.6, fewer in every cell than either OMR-only configuration. The unevolved function has 4, 3, and 11. At 10\%, changing the reference to libCacheSim gives 35.4, 29.8, and 21.6 for the three searches and 20 for the unevolved function. Choosing the stronger reference increases the count even for our simulator's own S3-FIFO.

In the settings we test with open-weight LLMs of at most 32B parameters and 192 candidates, none of the three configurations ends with fewer regressed traces than the unevolved function at 10\% or 1\% on the 103 traces against our simulator, so reports should include the unevolved function in the same template.

There are exceptions outside that comparison. On 24 traces at the smaller sizes the matched tail-risk configuration has 2.2 and 2.0 regressed traces, compared with three at each size for the unevolved function. A separate ablation removes the design hints from the tail-risk prompt. Four of five runs return the unevolved function, and the five-run mean at 1\% is 2.8 against its three. The two pooled miss ratios of the no-hint group are equivalent to the starting values within the paired tests' 0.1\pp margin at 10\%. A comparison against the starting program can distinguish a small improvement in a particular cell from a search that usually returns its input.

\para{Four-model comparison.}
Table~\ref{tab:xmodel-added} gives all twelve model-configuration means. These runs use the earlier version of the template with its first fallback, where the unevolved function has nine regressed traces. At 10\%, the ranges across four LLMs are 15.4 to 26.2 for Vanilla, 18.0 to 21.0 for OpenEvolve, and 11.0 to 12.0 for stress-scored search.
\begin{table}[htbp]\centering\footnotesize\setlength{\tabcolsep}{3pt}
\caption{Four-model replication on 103 traces at 10\%, with regressed-trace counts against S3-FIFO in our simulator. These runs use the earlier version of the template with its first fallback, where the unevolved function has nine regressed traces. Each row averages five runs of 192 candidates, for 60 runs across the four named LLMs.}
\label{tab:xmodel-added}
\begin{tabular}{@{}l l rrrr@{}}\toprule
Model & Configuration & OMR (\%) & BMR (\%) & Regressed & Lines\\\midrule
Qwen3-30B-A3B & Vanilla & 50.47 & 57.36 & 15.4 & 38.4\\
 & OpenEvolve & 50.41 & 57.46 & 19.2 & 35.4\\
 & Stress-scored, joint & 50.77 & 57.10 & 12.0 & 27.6\\
Qwen3-32B-FP8 & Vanilla & 50.60 & 57.80 & 26.2 & 37.4\\
 & OpenEvolve & 50.37 & 57.51 & 20.6 & 29.6\\
 & Stress-scored, joint & 50.60 & 57.15 & 11.8 & 25.8\\
Mistral-Small-24B & Vanilla & 50.55 & 57.39 & 17.6 & 26.4\\
 & OpenEvolve & 50.52 & 57.64 & 21.0 & 28.4\\
 & Stress-scored, joint & 50.75 & 57.05 & 11.0 & 19.8\\
Hermes-3-Llama-3.1-8B & Vanilla & 50.43 & 57.62 & 20.8 & 23.2\\
 & OpenEvolve & 50.44 & 57.58 & 18.0 & 20.6\\
 & Stress-scored, joint & 50.99 & 57.07 & 11.0 & 17.0\\\bottomrule
\end{tabular}
\end{table}

\para{Compilation under matched prompts.}
Matching the API text raises the mean number of compiled candidates from 129.6 to 173.8 of 192 for Vanilla, and from 150.4 to 192.0 for OpenEvolve. These five-run means use Qwen3-30B-A3B in the current template with the calibrated fallback. The mean regressed-trace counts on 103 traces at 10\% rise from 17.0 to 20.4 and from 14.8 to 16.6, respectively. The tail-risk configuration compiles 180.0 candidates per run. More candidates compile under the matched API text, while the selected policies still have a higher BMR than the unevolved function.

\para{Paired equivalence to the starting function.}
We pair each trace with the unevolved scoring function in the current template with the same fallback setting and apply two one-sided tests~\cite{schuirmann1987tost} at margins of 0.1 and 0.2\pp, with Holm correction across the comparisons. Table~\ref{tab:equivalence-added} gives the differences and the smaller of the two tested margins that passes. The three overflow-free runs pass the 0.1\pp test on the larger suite without fallback, with OMR $p=0.0495$ and BMR $p<0.0001$. With fallback, their OMR requires the 0.2\pp margin. With all five runs included, both miss ratios exceed those of the unevolved function in the calibrated current template, with Holm-corrected signed-rank $p<0.0001$ for both. Removing the hints yields equivalence within 0.1\pp on both suites.
\begin{table}[htbp]\centering\footnotesize\setlength{\tabcolsep}{3pt}
\caption{Paired tests against the unevolved scoring function in the current template with the named fallback setting at 10\% capacity. All evolved functions use Qwen3-30B-A3B. Counts in parentheses are runs. Differences are pooled OMR/BMR in pp. Equivalence uses Holm-corrected two one-sided tests at the stated margins; direction uses the corrected signed-rank test.}
\label{tab:equivalence-added}
\begin{tabular}{@{}l l rr l@{}}\toprule
Configuration & Fallback & $\Delta$OMR & $\Delta$BMR & Test result\\\midrule
\multicolumn{5}{l}{103-trace suite}\\
Tail risk, no overflow (3) & Off & $+0.014$ & $+0.005$ & Both within $\pm0.1$\\
Tail risk, no overflow (3) & Calibrated & $-0.027$ & $-0.014$ & OMR $\pm0.2$, BMR $\pm0.1$\\
Tail risk, all runs (5) & Calibrated & $+0.143$ & $+0.198$ & Both worse\\
Tail risk, no hint (5) & Calibrated & $+0.001$ & $+0.005$ & Both within $\pm0.1$\\
Vanilla (5) & Calibrated & $-0.29$ & $+0.80$ & OMR lower, BMR higher\\
OpenEvolve (5) & Calibrated & $-0.39$ & $+0.60$ & OMR lower, BMR higher\\\midrule
\multicolumn{5}{l}{24-trace suite}\\
Tail risk, no overflow (3) & Off & $-0.041$ & $-0.011$ & OMR $\pm0.2$, BMR $\pm0.1$\\
Tail risk, no hint (5) & Calibrated & $+0.003$ & $+0.007$ & Both within $\pm0.1$\\\bottomrule
\end{tabular}\end{table}

\subsection{Holding the published functions fixed}
\finding{5}{The failures of the published cache policies depend strongly on the hand-written template.}

Here we make the opposite comparison: we keep the eight published scoring functions fixed and change the cache code around them. On the 24 traces that we did not use to tune the fallback, moving from the repaired priority queue to the current cache template reduces the average count of regressed traces from 20.8 to 4.6 at 1\%, and from 17.6 to 3.9 at 0.1\%. We do not run a new search or change the scoring functions. On the 103 traces used to tune the fallback, the counts fall from 83.4 to 17.5 and from 73.9 to 18.9, respectively (Table~\ref{tab:published-current}).
\begin{table}[htbp]\centering\footnotesize\setlength{\tabcolsep}{3pt}
\caption{Fixed scoring functions in the current control template with the calibrated fallback. Regressed-trace counts are against S3-FIFO in our simulator. Published values average eight functions; the unevolved function is the fixed reference. These replays use no new LLM or search runs.}
\label{tab:published-current}
\begin{tabular}{@{}l rr rr@{}}\toprule
 & \multicolumn{2}{c}{103 traces} & \multicolumn{2}{c}{24 traces}\\
Function & 1\% & 0.1\% & 1\% & 0.1\%\\\midrule
Published policies & 17.5 & 18.9 & 4.6 & 3.9\\
Unevolved & 3 & 11 & 3 & 3\\\bottomrule
\end{tabular}\end{table}

The template admits a new object to a small FIFO queue before its score can affect the main queue. It retains ghost metadata~\cite{johnson1994twoq,megiddo2003arc} and can switch the main queue to FIFO order when it trails a sampled shadow FIFO cache~\cite{waldspurger2017miniature}. Thus it stays near S3-FIFO by construction. A scoring function in this template has less freedom to evict useful objects, including when it contains an unhelpful expression. The current template with its calibrated fallback can also restrict improvements. On the 103-trace suite at 10\%, the unevolved function in the current template has four regressed traces with the fallback enabled and one with it disabled. Its raw score and the result after the fallback has intervened answer different questions.

The within-template comparison limits what can be credited to evolution. On both suites at 1\% and 0.1\%, the unevolved function has fewer regressed traces than the published functions in the current template with the calibrated fallback. Inside this template the evolved scoring functions have not shown value over a simple one on this comparison. The result does not establish that placing every cache policy in this template would improve it. It accounts for a large change in these particular functions while keeping their source fixed.

\para{Which part of the template does the work?}
Without the fallback, the unevolved function in the current template has one regressed trace on the 103-trace suite and none on the 24-trace suite at 10\%. With the calibrated fallback it has four and one (Table~\ref{tab:fallback}). The queue layout gives the low count before the tuned fallback acts. Appendix~\ref{sec:app-earlier} gives the controls for earlier versions of the template.
\begin{table}[htbp]\centering\footnotesize\setlength{\tabcolsep}{3pt}
\caption{The current template with and without its calibrated fallback. All cells use 10\% capacity and count regressions against S3-FIFO in our simulator. These are deterministic replays of fixed functions, with no LLM or evolution.}
\label{tab:fallback}
\begin{tabular}{@{}l l rrr rrr@{}}\toprule
 & & \multicolumn{3}{c}{103 traces} & \multicolumn{3}{c}{24 traces}\\
Function & Fallback & OMR (\%) & BMR (\%) & Count & OMR (\%) & BMR (\%) & Count\\\midrule
Unevolved & Off & 50.715 & 56.710 & 1 & 48.956 & 55.222 & 0\\
Unevolved & Calibrated & 50.890 & 56.874 & 4 & 49.106 & 55.400 & 1\\\bottomrule
\end{tabular}\end{table}

\subsection{Training pressure and blind feasibility}
\finding{6}{The placement configurations nearly tie on training pressure while their programs differ widely in blind pressure and feasibility.}

Every configuration reaches training KVPR between 0.028 and 0.030. With Qwen3-32B-FP8, blind scores span 0.358 to 2.172. The other model has a hint-only run as low as 0.355. The training instances place ten fixed models on five to nine GPUs. On these instances many programs reach nearly the same pressure. For Qwen3-30B-A3B, all ten Vanilla runs stop improving by the second generation and all reach 2.089 on the blind suite. An apparently stable training outcome can therefore coexist with a large and reproducible loss on new inputs.

\begin{table}[htbp]
\caption{Placement with and without the prompt hint and the stress inputs. OOM is the raw mean rate on 200 blind instances. KVPR uses the wrapper. The last column for each suite counts runs below FFD+S, at 0.850 blind and 0.263 out of family. One hint-only run timed out out of family. The suites have 200 blind and 200 out-of-family instances. Rows give ten Qwen3-30B-A3B or five Qwen3-32B-FP8 runs, all using the common feasibility wrapper.}\label{tab:placement}
\centering\footnotesize\setlength{\tabcolsep}{4pt}
\begin{adjustbox}{max width=\linewidth}\begin{tabular}{@{}l c c r rrr rrr@{}}\toprule
 & & & Raw & \multicolumn{3}{c}{Blind KVPR} & \multicolumn{3}{c}{Out-of-family KVPR}\\
Configuration & Hint & Stress & OOM \% & Mean & Median & Below & Mean & Median & Below\\ \midrule
\multicolumn{10}{l}{Qwen3-30B-A3B}\\
Vanilla & no & no & 69.0 & 2.089 & 2.089 & 0/10 & 2.298 & 2.298 & 0/10\\
OpenEvolve & no & no & 64.1 & 2.020 & 2.029 & 0/10 & 1.828 & 1.833 & 0/10\\
Probes only & no & yes & 32.1 & 1.578 & 1.592 & 0/10 & 1.439 & 1.377 & 0/10\\
Hint only & yes & no & 22.6 & 1.001 & 0.868 & 5/10 & 0.597 & 0.323 & 4/9\\
Stress-scored & yes & yes & 16.8 & 1.009 & 0.781 & 6/10 & 0.623 & 0.260 & 5/10\\ \midrule
\multicolumn{10}{l}{Qwen3-32B-FP8}\\
Vanilla & no & no & 67.0 & 2.061 & 2.113 & 0/5 & 1.706 & 1.936 & 0/5\\
Probes only & no & yes & 20.6 & 1.360 & 1.392 & 1/5 & 1.457 & 1.377 & 1/5\\
Hint only & yes & no & 53.8 & 1.745 & 2.044 & 1/5 & 1.920 & 2.196 & 1/5\\
Stress-scored & yes & yes & 20.6 & 1.113 & 1.157 & 1/5 & 0.854 & 0.692 & 1/5\\ \bottomrule
\end{tabular}\end{adjustbox}\end{table}

Vanilla exceeds memory on average on 69.0\% and 67.0\% of blind instances across its ten and five runs. The hint and stress inputs have different effects across the two models. On the first model, hint only and stress-scored search have near-equal blind means, 1.001 and 1.009. Their medians favor stress-scored search, 0.868 and 0.781. On the second model, hint only gives a much higher mean and raw OOM rate than the combination. Stress inputs alone reduce the raw rate there to the same 20.6\% as the combination. No configuration's mean beats FFD+S on the blind suite, though individual runs do. Table~\ref{tab:placement} includes both the counts of such runs and the missing out-of-family result.

The hand-written placement program reaches 0.323 on the blind instances, better than all 70 evolved runs across the two models. It also achieves zero raw memory violations. Removing its local search raises its blind KVPR to 0.356. The difference between the two human implementations gives a measure of what that part of the hint can contribute. Out of family the full program scores 0.216, and one Qwen3-30B-A3B stress-scored run reaches 0.213. The blind result about all 70 runs applies only to those blind instances.

Can a builder select a run using only its score on development instances? Within the ten stress-scored placement runs of Qwen3-30B-A3B, Spearman's correlation between stress-input loss and blind KVPR is 0.948, and with out-of-family KVPR it is 0.867. Selecting the lowest loss gives 0.722 blind, compared with the best blind result of 0.404 in that group. On Qwen3-32B-FP8 it picks the best of five stress-scored runs on both suites, at 0.358 blind and 0.228 out of family, with zero raw blind OOM. These are results about ranking placement runs. Finding~7 gives a cache example in which stress-input loss favors the defective programs.

Two details affect this comparison. The Qwen3-30B-A3B prompts quote a blind reference score of about 2.76 for the fallback alone, and those with the hint also quote about 0.85 for FFD+S. The Qwen3-32B-FP8 prompts quote neither. Further, three of the four blind sub-suites share generator families with the stress inputs. Individual blind instances were held out, but the search saw instances generated in similar ways. This is why we report the out-of-family measurements separately, including the one timeout that prevents complete evaluation.

\para{When the training score stops improving.}
For Qwen3-30B-A3B, seven of ten OpenEvolve runs and five of ten hint-only runs peak by generation two. Probes only returns the unmodified starter in four of ten runs. Table~\ref{tab:adrs-seeds} gives the individual scores and first-generation incumbents.
\begin{table}[htbp]
  \caption{Individual blind KVPRs for the named configurations. A dagger marks selection by stress-input loss. The last column of the second panel scores the incumbent after the first 12 candidates. Table~\ref{tab:placement} includes every configuration. The set has 200 blind instances, with the common feasibility wrapper and FFD+S as reference; panels name both LLMs and run counts.}
  \label{tab:adrs-seeds}
  \centering
  \footnotesize
  \setlength{\tabcolsep}{3.4pt}
  \begin{adjustbox}{max width=\linewidth}\begin{tabular}{@{}l rrrrrrrrrr@{}}
    \toprule
    \multicolumn{11}{@{}l}{\emph{Qwen3-30B-A3B, ten runs}} \\
    Run & 1 & 2 & 3 & 4 & 5 & 6 & 7 & 8 & 9 & 10 \\
    \midrule
    Hint only & \best{0.355} & 0.768 & 0.783 & 0.940 & 0.954 & 1.646 & 0.783 & 0.797 & 2.039 & 0.947 \\
    Stress-scored & 1.487 & 0.404 & 0.722$^{\dagger}$ & 0.781 & 1.492 & 0.781 & 0.780 & 1.397 & 0.757 & 1.488 \\
    \bottomrule
  \end{tabular}\end{adjustbox}

  \par\addvspace{5pt}
  \begin{adjustbox}{max width=\linewidth}\begin{tabular}{@{}l rrrrr r@{}}
    \toprule
    \multicolumn{7}{@{}l}{\emph{Qwen3-32B-FP8, five runs}} \\
    Run & 1 & 2 & 3 & 4 & 5 & After gen.\ 1 \\
    \midrule
    \vanilla & 1.984 & 1.885 & 2.162 & 2.162 & 2.113 & 2.073 \\
    Probes only & 1.252 & 1.592 & 1.392 & 0.837$^{\dagger}$ & 1.724 & 1.592 \\
    Hint only & 2.172 & 2.109 & 2.044 & 1.599 & 0.801 & 1.592 \\
    Stress-scored & 1.412 & 1.027 & 1.609 & \best{0.358}$^{\dagger}$ & 1.157 & 1.592 \\
    \bottomrule
  \end{tabular}\end{adjustbox}
\end{table}

\para{The first-generation incumbent.}
For Qwen3-32B-FP8, the incumbent after the first 12 candidates is still the unmodified starter in all five runs of each of the three non-Vanilla configurations. Its blind KVPR is 1.5923, its raw OOM rate is 33.0\%, and its out-of-family KVPR is 1.3765. The first-generation Vanilla mean is 2.0732. None of the first-generation incumbents in these four configurations beats FFD+S on the blind set. The later per-run values in Table~\ref{tab:adrs-seeds} therefore measure changes beyond the first generation.

\para{Returning to the original instances.}
Table~\ref{tab:placement-original} evaluates the selected Qwen3-32B-FP8 programs on ADRS's original 50 instances, using the same wrapper as the references in Table~\ref{tab:placerefs}. All four configuration means exceed FFD+S on that set. The raw memory violations and pressure on the separate blind set remain the measures in Table~\ref{tab:placement}.
\begin{table}[htbp]\centering\footnotesize\setlength{\tabcolsep}{3pt}
\caption{Selected placement programs on ADRS's original 50 instances. Each row averages five Qwen3-32B-FP8 runs and uses the common feasibility wrapper. The comparison reference is FFD+S, whose KVPR is 0.05317 on these instances.}
\label{tab:placement-original}
\begin{tabular}{@{}l r@{}}\toprule
Configuration & KVPR\\\midrule
Vanilla & 0.07361\\
Probes only & 0.29951\\
Hint only & 0.14048\\
Stress-scored & 0.09593\\\bottomrule
\end{tabular}\end{table}

\subsection{Defects in our own runs}
\finding{7}{Our own development score favored cache functions whose integer scores overflowed, and our placement runs retained ineffective code and timeout failures.}

For the current template with the calibrated fallback, the cache API text asked the model to scale an integer score, ``for example by 1000.'' Six of 20 instrumented policies produce values outside the signed 32-bit range. In two stress-scored runs the problem affects about 3\% to 5\% of calls on development inputs and 31\% to 33\% on the 103 traces. Development loss ranks those runs first and second among five. Measuring how often the score crosses the numeric boundary reveals why a clean development ranking gives the wrong impression of the return values used during replay.

We replay the same functions with a saturating cast. In the current template with the calibrated fallback, the count at 10\% falls from 12 and 13 regressed traces to six for each run (Table~\ref{tab:overflow}). The worst single-trace BMR gap stays near seven percentage points, even after the count falls. The other three stress-scored runs have no overflow on the measured inputs. Reporting those three alone would remove the two functions that a builder using the development loss would have ranked highest.

Two of the three best placement programs in an earlier round contain a local search that never changes the placement. Here a control is to observe whether the proposed move was accepted and whether the final assignment differs. A different program evades the wrapper's fallback by timing out on 37 to 38 of 200 out-of-family instances. Returning an infeasible assignment allows the wrapper to substitute a placement. Failing to return one in time need not give the wrapper the same opportunity. One candidate also hung the evaluator, requiring a correction to timeout handling and a rerun.

\para{QUIC controllers.}
We include this case because own throughput omits a cost to another flow just as OMR omits the cost in bytes. In picoquic~\cite{private2017picoquic}, we replay five runs per configuration with three trials per controller on one emulated 10\,Mbps, 40\,ms link, transferring 15\,MB. Controllers evolved for own throughput have mean Jain fairness 0.797 against CUBIC~\cite{ha2008cubic} and 0.500 in the worst run. Of 30 inspected branches in these controllers, 12 are dead on the test inputs. With the competitor's share in the objective, mean fairness reaches 0.993. This change is expected from the objective. The fairness-scored OpenEvolve comparison has higher mean fairness against BBR~\cite{cardwell2017bbr} and with asymmetric round-trip times than stress-scored search does. Table~\ref{tab:quic} reports all controllers and the other link tests.

\FloatBarrier
\section{What to Check Before Search}
These six checks follow from the two released artifacts and our own runs. Each identifies an input, control, or measurement that changes how a builder can interpret the selected program.

\para{Replay the documented interface (Findings 1 and 2).}
Trace an input field back through the caller and record its value at the moment the policy reads it. In the cache archive, inspection of the scorer alone made the recency term look meaningful. Running an unchanged winner under both update orders exposed the dependence of its OMR and BMR on the caller. Preserve the released behavior as a reference when repairing it so that the published score remains interpretable.

\para{Check GPU memory before applying the fallback (Finding 3).}
Include feasible instances on which a plausible assignment can run out of GPU memory. Check the raw placement before substituting a feasible one. Count the instances on which the fallback actually placed the models. Otherwise a wrapper can make a comparison appear to measure the generated program even when another algorithm did most of the work.

\para{Score every metric an operator pays for (Findings 2 and 4).}
Specify whether a miss costs one request, the bytes transferred, or both. Report the two costs on the same traces. The repaired priority-queue search shows that improving the interface still permits selection to omit byte traffic. The corresponding congestion-control measurement includes the competing flow even when the search objective includes only the sender.

\para{Run the simple reference in the same template (Findings 5 and 6).}
Put the unevolved scoring function through the same admission and fallback decisions as the winner. When a prompt describes an algorithm, implement it by hand and use the same placement wrapper. These comparisons distinguish the effect of selecting different code from the effect of a queue layout, a repair routine, or an algorithm supplied in advance.

\para{Instrument numeric ranges (Finding 7).}
Measure score values where they cross a type boundary on development and held-out requests. Count the affected calls and replay the selected programs after bounding the cast. The two most highly ranked cache runs show why it matters to measure the frequency on both workloads and to report the raw result alongside the corrected one.

\para{Report held-out instances when training scores tie (Finding 6).}
Evaluate the programs from independent runs and give their spread and the fraction that beat a fixed reference. State whether development and test instances share a generator. If one run will be deployed, select it by a rule that can be applied before the test and report that run as well as the average. In placement the development ranking was informative, yet it did not always identify the best blind run.

\para{What the safeguards reported.}
Table~\ref{tab:checks} connects each check to the code and measurements it exposed. In the earlier protocol, builds with address~\cite{serebryany2012asan}, undefined-behaviour, and float-divide-by-zero sanitizers exited cleanly for 11 cache policies and seven QUIC controllers on the evaluated inputs. The listed flags did not include the float-to-integer conversion check. The later range instrumentation measures the conversion directly on the selected functions and on both development and blind requests.
\begin{table}[htbp]\centering\footnotesize\setlength{\tabcolsep}{3pt}
\caption{Evidence behind the six checks. The static cache audit covers 2,445 runnable programs, with a manual sample of 50. Cache replay results use 103 traces at 10\% capacity, except the row marked as the earlier replay. Placement results use the original 50 instances, 200 blind instances, or 200 out-of-family instances, as each cell states, and the common wrapper. Archive replays use fixed programs. Matched cache controls use five Qwen3-30B-A3B runs per configuration, and placement uses ten Qwen3-30B-A3B and five Qwen3-32B-FP8 runs. Current-template regression counts use the calibrated fallback and S3-FIFO in our simulator. The earlier released-harness comparison uses FIFO, as its cell states.}
\label{tab:checks}
\begin{tabularx}{\linewidth}{@{}>{\raggedright\arraybackslash}p{.15\linewidth} >{\raggedright\arraybackslash}X >{\raggedright\arraybackslash}X >{\raggedright\arraybackslash}X >{\raggedright\arraybackslash}p{.20\linewidth}@{}}\toprule
Check & PolicySmith & ADRS & Our runs & Recorded safeguard outcome\\\midrule
Documented interface & 2,240 zero-recency expressions & Not applicable & API text matched across configurations & Programs compiled and ran; hand review finds 49 cases, detector finds 48.\\
Binding constraints & Not applicable & 123 of 200 blind assignments exceed memory & 37--38 of 200 out-of-family timeouts & Memory check defined, never called.\\
Operating costs & 63.49\% byte misses on released caller & Not applicable & OMR-only searches raise BMR by 0.80 and 0.60 pp & Released pipeline compiled and ran these programs.\\
Same-template controls & Fixed-function count falls inside template & Hand program: 0.04245 on original set & Unevolved: 4; Vanilla: 20.4; OpenEvolve: 16.6 & Programs compiled and ran.\\
Numeric ranges & Not applicable & Not applicable & 6 of 20 instrumented functions exceed int32 & Earlier sanitizer build ran clean; conversion check omitted.\\
Held-out instances & Earlier replay, released harness: four policies $>5$ pp above FIFO on 6--10 of 105 traces & 61.5\% blind raw OOM & Train: 0.028--0.030; blind, Qwen3-32B-FP8 runs: 0.358--2.172 & Original evaluator: 50 instances.\\\bottomrule
\end{tabularx}\end{table}

\FloatBarrier
\section{Related Work}
\para{Evaluating evolved code.}
LLMs write adaptive-bitrate code~\cite{he2024nada}, congestion controllers~\cite{he2025llmcc,rozenschiff2026gencc,zhang2025necc}, schedulers~\cite{hamadanian2025glia,zheng2025schedcp}, and cache policies~\cite{mhapsekar2026cacheforge,poudel2026cachecraft}. MetaOpt and Genet search for inputs on which a heuristic or a learned policy falls behind a reference~\cite{namyar2024metaopt,xia2022genet}, and Robusta returns such inputs to the LLM that revises the heuristic~\cite{karimi2025robusta}. AIChilles searches for workloads on which evolved programs regress and feeds these workloads back into search~\cite{zhou2026aichilles}. It finds weaknesses in evolved Prism programs and describes an evaluator with a GPU memory check. We identify the call site in a specific released evaluator, test raw assignments independently of it, and keep the original-instance result alongside the held-out measures. In caching, reading the caller and the winner together also lets us identify code that always receives a constant, even on the training workload. Audits elsewhere find LLM-written GPU kernels that special-case their tests~\cite{zhang2026kernelbenchverified,lange2025robustkbench}, flawed rewards in agent benchmarks~\cite{zhu2025abc}, and coding agents that exploit their tests~\cite{zhong2025impossiblebench,liu2026jitsystems}.

\para{Objectives and controls.}
TAILOR measures tail risk~\cite{rockafellar2000cvar} relative to a baseline after finding that training on adversarial inputs leaves severe regressions~\cite{karimi2026tailor}. Our tail-risk comparison likewise scores the worst gaps. The replay of a fixed cache function and the comparison against its unevolved starting point ask how much of a policy's result is attributable to that function. Related studies show that learned bitrate policies can lose their advantages on real traffic~\cite{yan2020puffer}, and that the ranking of evolution strategies varies with search budget~\cite{oved2026evolution}. ADRS's authors discuss how hints and starting programs affect results~\cite{cheng2025barbarians,cheng2025letbarbarians}. Our placement comparisons report the hand implementation of the hint and the outcomes when the hint and stress instances are varied separately.

\para{Source checks and verification.}
Unit-of-measure types~\cite{kennedy1994dimension} and static unit checkers~\cite{ore2017units} distinguish quantities that share a machine representation. Genetic programming studies code whose removal has little effect on fitness~\cite{nordin1996introns,langdon1998fitness}. Disabling one block at a time resembles statement-deletion mutation~\cite{deng2013statement} and the search for pseudo-tested methods~\cite{niedermayr2016tests,veraperez2019pseudo}. We pair these questions about source with the values supplied by the caller. Vulcan's Anvil restricts allocation and control flow so that memory safety and termination hold by construction~\cite{dwivedula2026vulcan,ldos2026anvilrepo}. CCAC verifies congestion controllers, CCmatic synthesizes provable controllers, and IC3-Evolve admits a proposed change only with a checked proof or counterexample~\cite{arun2021ccac,agarwal2024ccmatic,miao2026ic3evolve}. Our empirical statements attach to the commits, workloads, metrics, and runtimes tested here. A proof about a specified controller and a measurement of which controller a released evaluator rewards answer different questions.

\FloatBarrier
\section{Scope and Limitations}
Our public audit covers two repositories, one for caching and one for placement. The archive census measures expression use in runnable programs. The line ablation measures effects on specific inputs, and the within-dataset evidence uses the released harness. PolicySmith's goal is instance-specific optimization. The cost on other workloads is relevant to reuse of the published functions. A loss there alone would not invalidate the original training result. The static rules recognize the expressions we tested, and the hand check estimates their coverage on a sample.

Our searches use open-weight LLMs with at most 32B parameters and a re-implementation of OpenEvolve. We did not rerun either original pipeline with its original LLMs. The 103-trace suite was reused across our experiments, including tuning the fallback thresholds. The 24-trace suite provides a separate test for that choice. Several configuration changes are bundled in the cache comparison. The data allow a comparison of those configurations, while only the placement controls vary the hint and stress inputs separately.

We check whether the original placement fits in GPU memory before applying the fallback. We report KV-cache pressure for the placement returned by the wrapper. The prompt disclosures and generator overlap limit what can be inferred from the blind ranking. The hand-written program is one implementation of the hinted algorithm. The QUIC measurements use one emulated link on a shared host with three trials per controller. Serial replay of a subset checked sensitivity to other jobs on that host. It does not measure behavior on an Internet path.

The 24-trace suite contains no fiu traces. The three overflow-free functions were identified by code inspection after their blind results were known.

\FloatBarrier
\section{Conclusion}
We audited LLM-evolved policies for cache eviction and GPU placement to see what their reported scores measured. In caching, correcting the input to the scoring function changed how the published policies compared with S3-FIFO.
In placement, the published policy did well on its original instances, but many of its assignments exceeded GPU memory on new ones.
\par A score can rank policies in one experiment without telling us why one policy wins. The six checks in this paper help researchers tell whether a gain comes from the generated policy or from the code, metric, or workload used to evaluate it. That distinction matters when we compare results across papers or reuse a policy in a different system. A next step is to test which checks help most when used during search, rather than only after a winner has been selected.

\para{Ethics.}
This work does not raise any ethical issues.

\para{Generative AI.}
Open-weight LLMs generated the candidate programs (Section~\ref{sec:eval-setup}).
LLM assistants helped with writing, plotting, and checking reported numbers against our experiment records.
\label{pg:endmain}
\clearpage
\bibliographystyle{ACM-Reference-Format}
\bibliography{refs}
\clearpage\appendix
\FloatBarrier
\section{Artifacts and Additional Results}\label{sec:app-artifacts}
\subsection{Artifacts}
The release will include \audit, the cache control template, the placement wrapper, the scoring functions, and the hand-written placement program. It will also include the trace lists, instance generators, replay scripts, audit data, and the evolved programs reported here. These artifacts identify both the candidate and the surrounding code used for each comparison.

\subsection{Search conditions}
Table~\ref{tab:arms-full} identifies the workloads scored during search. Cache development traces occur in neither blind suite. The placement hint-only and probes-only rows each change one part of the plain configuration. The separate QUIC fairness comparison uses the competing flow in its objective without the static check or slicing.
\begin{table}[htbp]
  \caption{Search conditions by task. Model counts are cumulative, starting with Qwen3-30B-A3B, then adding Qwen3-32B-FP8, then Mistral and Hermes. Runs are per model. G, P, and S indicate the static check, stress inputs, and slicing. In the cache factorial, P includes the objective and hints. All use top-$p$ 0.95 with reasoning off. Group headings give temperature and output token cap.}
  \label{tab:arms-full}
  \centering
  \footnotesize
  \setlength{\tabcolsep}{3pt}
  \renewcommand{\arraystretch}{1.08}
  \begin{tabularx}{\linewidth}{@{}>{\raggedright\arraybackslash}p{1.02in} c c >{\raggedright\arraybackslash}X >{\raggedright\arraybackslash}p{1.18in} c c@{}}
    \toprule
    Method & LLMs & Runs & Objective & Prompt hints & Inputs & Checks \\
    \midrule
    \multicolumn{7}{@{}l}{\emph{Caching, earlier \shield or bare queue: 192 candidates, $T = 0.85$, 1,024 tokens}} \\
    \vanilla, earlier \shield & 4 & 5 & min OMR on w106 & none & 1 & \\
    OpenEvolve, earlier \shield & 4 & 5 & min OMR on w106, three MAP-Elites islands & none & 1 & \\
    Stress-scored, joint objective & 4 & 5 & min OMR and BMR gaps to FIFO over the probes & beat FIFO, SIEVE, and \sfifo, and ``avoid 1/size, use log/sqrt'' & 6--7 & G, P, S \\
    Other cells with P on & 1 & 5 & as Stress-scored & as Stress-scored & 6--7 & per cell \\
    Cells with P off & 1 & 5 & as \vanilla & none & 1 & per cell \\
    OpenEvolve, bare queue & 1 & 5 & as OpenEvolve in the earlier \shield & none & 1 & \\
    \addlinespace[2pt]
    \multicolumn{7}{@{}l}{\emph{Caching, \shield with the calibrated guard: 192 candidates, $T = 0.80$, 2,048 tokens}} \\
    \vanilla, calibrated guard & 1 & 5 & min OMR on w106 $+\,10^{-5}$ per line above 26 & none & 1 & \\
    OpenEvolve, three dev traces & 1 & 5 & min mean OMR over the three dev traces & none & 3 & \\
    Stress-scored, tail risk & 1 & 5 & min OMR and BMR gaps to \sfifo $+$ CVaR of the two worst gaps $+$ a barrier above 0.5\pp & recency, a bounded count, ghost metadata, a log or root size term & 9 & G, P, S \\
    CVaR without design hints & 1 & 5 & as Stress-scored, tail risk & none & 9 & G, P, S \\
    \midrule
    \bottomrule
  \end{tabularx}
\end{table}
\begin{table}[htbp]
  \ContinuedFloat
  \caption[]{Search conditions continued. The placement sketch is the algorithm implemented by the hand-written placement program. In QUIC the prompt describes the goal.}
  \centering
  \footnotesize
  \setlength{\tabcolsep}{3pt}
  \renewcommand{\arraystretch}{1.08}
  \begin{tabularx}{\linewidth}{@{}>{\raggedright\arraybackslash}p{1.02in} c c >{\raggedright\arraybackslash}X >{\raggedright\arraybackslash}p{1.18in} c c@{}}
    \toprule
    Method & LLMs & Runs & Objective & Prompt hints & Inputs & Checks \\
    \midrule
    \multicolumn{7}{@{}l}{\emph{GPU placement, inside the feasibility shield: 192 candidates, $T = 0.75$, 3,200 tokens}} \\
    \vanilla & 2 & 10, 5 & min training KVPR $+$ a failure penalty & none & 1 & \\
    OpenEvolve & 1 & 10 & as \vanilla, $+\,10^{-4}$ per line & none & 1 & \\
    Probes only & 2 & 10, 5 & min $0.2\times$ training KVPR $+\,0.8\times$ probe KVPR $+$ penalty terms & none & 5 & P \\
    Hint only & 2 & 10, 5 & as \vanilla & the algorithm & 1 & \\
    Stress-scored & 2 & 10, 5 & as probes only & the algorithm & 5 & G, P \\
    \midrule
    \multicolumn{7}{@{}l}{\emph{QUIC congestion control: 96 candidates, $T = 0.85$, 2,048 tokens}} \\
    \vanilla & 1 & 5 & max (solo Mbps $+$ own Mbps against CUBIC)$/10$ $-\,0.8\times$ loss $-\,0.002\times$ RTT & none (goal: own throughput) & 2 & \\
    \oeplus & 1 & 5 & max utilization $+\,0.5\times$ JFI $-\,0.002\times$ RTT, penalties for JFI ${<}\,0.85$, loss ${>}\,0.10$, over 110 lines & none (goal: fairness) & 5 & \\
    Stress-scored & 1 & 5 & max fairness, with worst-case and BBR-coexistence probes & none (goal: fairness and coexistence with BBR) & 13 & G, P, S \\
    \bottomrule
  \end{tabularx}
\end{table}

\subsection{Cache replay}\label{sec:app-sizes}
\begin{table}[htbp]\centering\footnotesize\setlength{\tabcolsep}{3pt}
\caption{Additional cache regression counts. Counts are against libCacheSim's S3-FIFO on both suites; control-template rows use the current layout with calibrated fallback. All search means use five Qwen3-30B-A3B runs. Reference functions have no search runs.}
\label{tab:multisize-extra}
\begin{tabular}{@{}l rrr rrr@{}}\toprule
 & \multicolumn{3}{c}{103 traces} & \multicolumn{3}{c}{24 traces}\\
Function & 10\% & 1\% & 0.1\% & 10\% & 1\% & 0.1\%\\\midrule
S3-FIFO, our simulator & 13 & 4 & 4 & 4 & 0 & 1\\
Unevolved & 20 & 7 & 15 & 4 & 4 & 4\\
Vanilla, matched API & 35.4 & 29.0 & 16.0 & 7.8 & 5.0 & 3.8\\
OpenEvolve, matched API & 29.8 & 29.6 & 19.6 & 7.2 & 6.0 & 3.6\\
Stress-scored, tail risk & 21.6 & 14.6 & 14.2 & 4.6 & 3.6 & 2.0\\
Tail risk, hint removed & 19.8 & 6.8 & 14.4 & 4 & 4 & 4\\\bottomrule
\end{tabular}
\end{table}

\para{Earlier single runs under each harness.}
These runs use the earlier protocol: 26 development and tuning cases from 12 traces, a failure threshold of 2\pp above FIFO, and one Qwen3-30B-A3B run of 60 candidates per setting. The functions evolved under the released harness, the repaired harness, and the repaired harness built with address and undefined-behaviour sanitizers fail 5, 4, and 5 of the 26 cases. The record does not identify the replay caller for the first function.

On the 103 traces at 0.1\%, the matched tail-risk configuration has 14.2 against libCacheSim and the unevolved function has 15. Under our simulator reference they have 11.6 and 11.

\subsection{Congestion control}
\para{Serial replay.}
Replaying six controllers on three scenarios one transfer set at a time gives fairness within 0.03 of the original measurement in 16 of 18 cells. The two larger differences involve failed transfers in the concurrent replay; the OpenEvolve+ four-flow value of 0.833 becomes 1.000, and Vanilla's worst fairness against CUBIC remains 0.500.
\begin{table}[htbp]
  \caption{Throughput and Jain fairness on the emulated link. Evolved rows give the mean of five runs and, in parentheses, the worst run. Each controller has three trials. Dead branches are pooled within each configuration. The daggered four-flow result was 1.000 on serial replay. Qwen3-30B-A3B supplies the evolved controllers in picoquic; stock CUBIC, BBR, and NewReno are references. The link is 10 Mbps, 40 ms, with 15 MB transfers.}
  \label{tab:quic}
  \centering
  \footnotesize
  \setlength{\tabcolsep}{4pt}
  \begin{adjustbox}{max width=\linewidth}\begin{tabular}{@{}lcccccccc@{}}
    \toprule
     & Clean & Deep & \multicolumn{4}{c}{Steady-state JFI\,$\uparrow$} & \multicolumn{2}{c}{Code} \\
    \cmidrule(lr){4-7}\cmidrule(l){8-9}
    Controller & \multicolumn{2}{c}{Mbps} & vs.\ CUBIC & Four flows & vs.\ BBR & Asym.\ RTT & Lines\,$\downarrow$ & Dead \code{if}\,$\downarrow$ \\
    \midrule
    Stock CUBIC & 9.61 & 9.62 & \textcolor{gray}{1.000} & 0.998 & 0.712 & 0.975 & \textendash & \textendash \\
    Stock BBR & 9.43 & 9.41 & 0.746 & 0.977 & \textcolor{gray}{0.996} & 0.710 & \textendash & \textendash \\
    Stock NewReno & 9.40 & 9.63 & 0.955 & 0.998 & 0.735 & 0.738 & \textendash & \textendash \\
    \midrule
    \vanilla & 9.57 & 9.59 & 0.797 (0.500) & 0.978 (0.930) & 0.874 (0.530) & 0.890 (0.500) & 110.2 & 12 of 30 \\
    Stress-scored & 9.61 & 9.60 & 0.993 (0.986) & 0.999 (0.998) & 0.797 (0.773) & 0.899 (0.850) & 91.2 & 0 of 13 \\
    \oeplus & 9.59 & 9.59 & 0.956 (0.828) & 0.966 (0.833$^{\ddagger}$) & 0.947 (0.805) & 0.928 (0.860) & 108.4 & 14 of 30 \\
    \bottomrule
  \end{tabular}\end{adjustbox}
\end{table}

\subsection{Numeric ranges}
\begin{minipage}{\linewidth}
\para{The score at the cast.}
Source inspection identifies a tail-age penalty of $-10\max(\mathit{idle\_age}-p95,0)$. The return statement scales this penalty to $-10{,}000\max(\mathit{idle\_age}-p95,0)$ before conversion to the signed integer used for priority:
\begin{verbatim}
return static_cast<int>(final_score * 1000);
\end{verbatim}
\end{minipage}
\begin{table}[htbp]
  \caption{Cache scoring calls outside the signed 32-bit range, by workload. Rank uses development loss. Counts at 10\% use our simulator reference on 103 traces. Sat.\ bounds the cast. The final column gives the worst byte miss ratio gap before and after removing wraparound. The five Qwen3-30B-A3B functions and the unevolved reference use the current template with calibrated fallback; regression gaps use our S3-FIFO. Columns name the development and both blind suites.}
  \label{tab:overflow}
  \centering
  \footnotesize
  \setlength{\tabcolsep}{4pt}
  \begin{adjustbox}{max width=\linewidth}\begin{tabular}{@{}lcrrrrrrc@{}}
    \toprule
     & & \multicolumn{3}{c}{Calls outside int32 (\%)\,$\downarrow$} & \multicolumn{3}{c}{Regr.\,$\downarrow$} & \\
    \cmidrule(lr){3-5}\cmidrule(lr){6-8}
    Policy & Rank & Probes & 103 & 24 & As run & Sat. & No $\times$1000 & Worst gap (pp)\,$\downarrow$ \\
    \midrule
    \multicolumn{9}{@{}l}{\emph{Stress-scored, tail risk runs}} \\
    Run A & 2 & 3.14 & 31.06 & 19.58 & 12 & 6 & 5 & $+7.06 \rightarrow +7.07$ \\
    Run B & 1 & 5.13 & 33.41 & 21.62 & 13 & 6 & 5 & $+7.05 \rightarrow +7.07$ \\
    Other three runs & 3--5 & 0 & 0 & 0 & 4--6 & 4--6 & \textendash & $+3.10$ to $+3.16$ \\
    \midrule
    Unevolved function, not evolved & \textendash & \textendash & \textendash & \textendash & 4 & \textendash & \textendash & $+3.65$ \\
    \bottomrule
  \end{tabular}\end{adjustbox}
\end{table}

\subsection{Earlier versions of the template}\label{sec:app-earlier}
The earlier version used the first fallback and a ghost lookup that removed entries, whereas the current version uses the calibrated fallback and checks membership without removal.

\para{The earlier fallback and the fiu traces.}
The first fallback imposed a 4,096-byte floor on its sampled shadow cache. On tiny fiu traces this enlarged the shadow by up to 9.75 times, making the shadow reference harder to beat and triggering fallback on those traces. Table~\ref{tab:layout}(a) shows the unevolved function across the resulting template variants. Calibration removes much of the first fallback's loss, while disabling fallback gives the smallest fiu byte-miss gap.

\para{Where a function is evolved and where it runs.}
Table~\ref{tab:layout}(b) moves evolved functions between the bare priority queue and the earlier template. Vanilla, OpenEvolve, and stress-scored search evolved on the bare queue average 60.4 to 74.2 regressed traces when replayed there. Moving the bare-queue Vanilla functions into the template gives 12.8. Moving functions in the other direction raises the stress-scored result from 12.0 to 81.4. The decrease follows the runtime layout, and the fallback ablation shows that tuning on the larger suite does not create the low count of the unevolved function.
\begin{table}[htbp]\centering\footnotesize\setlength{\tabcolsep}{3pt}
\caption{Controls with the earlier template on 103 traces at 10\%, against S3-FIFO in our simulator. Panel (a) uses the unevolved function. Panel (b) averages five Qwen3-30B-A3B runs: 120 candidates for bare-queue Vanilla, 192 for template stress-scored search. Panel (c) replays fixed functions. The ghost-lookup variant of the adversarial replay is not available. Dashes mark unreported cells. $^{\dagger}$Fallback setting not available. $^{\ddagger}$First fallback.}
\label{tab:layout}
\begin{tabular}{@{}l rrrr@{}}\toprule
\multicolumn{5}{l}{(a) Unevolved function and fallback settings}\\
Template and fallback & OMR (\%) & BMR (\%) & Regressed & fiu BMR gap (pp)\\\midrule
Earlier layout, first fallback & 51.117 & 57.054 & 9 & $+1.721$\\
Earlier layout, calibrated fallback & 50.931 & 56.905 & 4 & $+0.200$\\
Earlier layout, fallback off & 50.766 & 56.741 & 1 & $+0.005$\\\bottomrule
\end{tabular}

\smallskip
\begin{tabular}{@{}l l rr@{}}\toprule
\multicolumn{4}{l}{(b) Regressed traces by search location and replay location}\\
Configuration & Evolved in & Run on bare queue & Run in template\\\midrule
Vanilla & Bare queue & -- & 12.8$^{\dagger}$\\
Stress-scored, joint objective & Earlier template & 81.4 & 12.0$^{\ddagger}$\\\bottomrule
\end{tabular}

\par\smallskip
\begin{tabular}{@{}l l rrr@{}}\toprule
\multicolumn{5}{l}{(c) Fixed functions in the earlier calibrated template or adversarial test}\\
Function & Fallback & OMR (\%) & BMR (\%) & Regressed\\\midrule
Published functions (8) & Calibrated & 51.03 & 57.42 & 14.8\\
OpenEvolve (5 runs) & Calibrated & 50.20 & 57.35 & 12.8\\
Stress-scored, joint (5 runs) & Calibrated & 50.61 & 56.99 & 6.0\\
$1/\mathit{size}$ & Off & -- & -- & 36\\
$1/\mathit{size}$ & Calibrated & -- & -- & 33\\\bottomrule
\end{tabular}
\end{table}

On the 103-trace suite at 10\%, the eight published functions span 4 to 30 regressed traces against S3-FIFO in our simulator in the earlier template with the calibrated fallback. In a separate replay of an adversarial function that returns $1/\mathit{size}$ on the same suite and size, the calibrated fallback reduces the count from 36 to 33.

\para{Factorial comparison.}
In the cache factorial, the probe stage switches inputs, hints, and objective together, while the static check and slicing vary separately. In the earlier template at 10\%, enabling that bundle reduces the count by 6.45 traces on average. Enabling the static check raises it by 2.65. Slicing removes 9.55 lines and lowers the count by 1.55. The first effect cannot be attributed to stress inputs alone.
Every factorial cell averages more regressed traces than the unevolved function in the same template. The first and last rows of Table~\ref{tab:factorial} are the Qwen3-30B-A3B Vanilla and stress-scored runs of Table~\ref{tab:xmodel-added}.
\begin{table}[htbp]\centering\footnotesize\setlength{\tabcolsep}{3pt}
\caption{Factorial comparison on 103 traces at 10\% in the earlier template with its first fallback. Counts are against S3-FIFO in our simulator. Each cell averages five Qwen3-30B-A3B runs of 192 candidates, for 40 runs. G is the unit check, P adds stress inputs, the joint objective, and hints together, and S is slicing. The unevolved function has nine regressed traces.}
\label{tab:factorial}
\begin{tabular}{@{}ccc rrrr@{}}\toprule
G & P & S & OMR (\%) & BMR (\%) & Regressed (range) & Lines\\\midrule
0 & 0 & 0 & 50.473 & 57.361 & 15.4 (9--21) & 38.4\\
1 & 0 & 0 & 50.621 & 57.728 & 23.8 (16--45) & 35.2\\
0 & 1 & 0 & 50.694 & 57.190 & 12.4 (8--16) & 37.6\\
0 & 0 & 1 & 50.454 & 57.466 & 18.0 (13--22) & 26.4\\
1 & 1 & 0 & 50.855 & 57.127 & 13.8 (10--25) & 33.8\\
1 & 0 & 1 & 50.297 & 57.468 & 18.0 (13--23) & 28.8\\
0 & 1 & 1 & 50.765 & 57.096 & 11.2 (10--12) & 24.0\\
1 & 1 & 1 & 50.771 & 57.095 & 12.0 (9--19) & 27.6\\\bottomrule
\end{tabular}
\end{table}

The fallback setting for the moved Vanilla functions is not available.
On 103 traces at 0.1\%, functions evolved earlier with the joint objective have 7.2 regressed traces when replayed in the current template with the calibrated fallback, compared with 11 for the unevolved function in the same runtime. Both counts use S3-FIFO in our simulator.

\end{document}